\documentclass[%
 onecolumn,
 superscriptaddress,
 raggedbottom,
 amsmath,amssymb,
 aps,
 physrev,
]{revtex4-2}

\usepackage{graphicx}
\usepackage{dcolumn}
\usepackage{bm}
\usepackage{braket}
\usepackage{xcolor}
\usepackage[normalem]{ulem}

\newcommand{\safefig}[2]{%
  \IfFileExists{#1}%
    {\includegraphics[width=#2]{#1}}%
    {\fbox{\parbox[c][2.5cm][c]{#2}{\centering Missing figure:\\ \texttt{\detokenize{#1}}}}}%
}

\begin{document}

\title{Intensity-Constrained Markov Random Field Maximum A Posteriori Estimation on Extended Bose--Hubbard Lattices}

\author{Tatum Middleton}
 \email{Contact author: tatum.middleton@colorado.edu}

\affiliation{JILA and Department of Physics, University of Colorado, Boulder, Colorado 80309, USA}

\date{November 30, 2026}

\begin{abstract}
Current qubit-based encodings of maximum a posteriori (MAP) estimation problems on Markov random fields (MRFs) use multiple qubits to encode the multi-level pixel values of an image. We use a Fock-space encoding on the extended Bose--Hubbard Hamiltonian, in which each pixel is represented by a single bosonic site whose occupation is its label. Quadratic data and smoothness terms map exactly onto the extended Bose--Hubbard model, with site-dependent on-site repulsion, attractive pairwise interactions, and an external chemical potential representing a noisy data term. In practice, we use a zero-padding uniform on-site potential for hardware realism. Starting with a fixed particle number $N$, particle-number conservation enforces the total-intensity constraint throughout the evolution. Hopping dynamics are utilized for an adiabatic quantum algorithm, producing an atomic ground-state filling approximating the MAP labeling for fixed $N$. We present two-site time-dependent variational principle (TDVP) simulations on $7\times 7$ lattices benchmarked against number-conserving classical algorithms. The simulations approximate the constrained optimum, with accuracy improving with longer ramps, but provide no evidence of quantum advantage. The mapping offers a hardware-native testbed for constrained analog quantum optimization.
\end{abstract}

\maketitle

\section{\label{sec:intro}Introduction}

Programmable quantum simulators have become a ubiquitous part of atomic, molecular, and optical physics, and are now large and controllable enough that new research areas have opened in trying to make use of their computational properties. An example of this type of quantum simulator is the ultra-cold neutral-atom simulator, which can realize a wide variety of Hamiltonians. One such Hamiltonian is the extended Bose--Hubbard model (eBHM), which has been widely studied as an object of interest in physics~\cite{QSimsColdAtoms}, but also has promising applications to solving computational problems. This Hamiltonian has been realized in the lab~\cite{Weckesser2025}, and features many terms that are desirable when considering computational usefulness. The main properties of the eBHM are that it contains on-site, Rydberg-dressed, and chemical potential terms, all of which can be harnessed in computational problems. To successfully harness this computational power, one must consider quantum algorithms that are compatible with the Hamiltonian of interest. One such algorithm that has had success on ultra-cold neutral-atom Hamiltonians is the adiabatic quantum algorithm. Adiabatic quantum computation (AQC) has been tested across a wide variety of problems, such as D-Wave's quantum annealing solutions of quadratic unconstrained binary optimization (QUBO) problems, as well as the maximum independent set problem, solved using Rydberg arrays~\cite{Johnson2011,Ebadi2022}. In an adiabatic quantum algorithm, a cost function is encoded in a problem Hamiltonian $H_P$. The ground state of an initial Hamiltonian $H_i$ is evolved while the Hamiltonian is parametrically interpolated to $H_P$, slowly enough that the resulting state is one of low cost with respect to the cost function~\cite{FarhiAdiabatic, RevAQCLidar}.

Previous work on AQC for optimization problems has generally used qubits for solving problems in binary variables, requiring specialized encodings, including one-hot encoding~\cite{LucasOneHot,braunstein2024quantumhybridstereomatchingnonlinear}, domain-wall encoding~\cite{ChancellorDomainwall}, or binary encodings~\cite{KarimiBinary}, to map a target problem with multi-level variables onto binary variables, at the cost of some error or accuracy hit in the final solution. Further, a multi-qubit cost is incurred for each multi-level variable encoded. For example, in maximum a posteriori (MAP) estimation on a Markov random field (MRF)~\cite{GemanGeman1984}, each pixel $p$ of an image takes one of $K$ intensity labels $x_p \in \{0,\dots,K-1\}$.

While widely applicable, MRF MAP is classically solvable in polynomial time~\cite{Greig1989,Ishikawa2003} for many of its simplest formulations. This changes, however, when a cardinality constraint is introduced. One such constraint would be enforcing an image with pixel set $\mathcal{P}$ to have $\sum_{p\in\mathcal{P}} x_p = N$, or in other words, enforcing a total intensity constraint on the image. The problem is now possibly more difficult for classical solvers, and while it can be solved for certain $N$ using Lagrange multiplier methods~\cite{Everett1963}, there is no guaranteed solution via the Lagrange multiplier method at certain $N$, requiring classical solvers to fall back on heuristic, suboptimal methods when exact solutions possibly fail. Other previous works have explored quantum annealing on XY-mixers to solve these constrained problems~\cite{QAConstrainedOpt}.

In this work, we compare the eBHM to classical methods for solving cardinality-constrained MRF MAP problems. For the example problem class of image restoration, pixel values are encoded at each lattice site by the number of atoms $n_p$ at that site. Particle conservation enforces that $\sum_{p} n_p = N$, i.e., that the total number of bosons in the lattice is conserved at $N$. The data terms are encoded by a site-resolved chemical potential $\mu$ over the lattice, and the quadratic smoothness prior is encoded by the on-site interaction $U$ and the Rydberg-dressed pairwise interaction $V$. Using AQC, a superfluid ground state of fixed $N$ is prepared, and the data term $\mu$ is switched on while the hopping $J$ is ramped down in time. To evaluate this algorithm, we simulate a $7\times 7$ lattice using the time-dependent variational principle (TDVP) in TeNPy~\cite{TDVPCirac,TeNPy2018,TeNPyCode, TwoSiteTVDP}. We find that, given site-resolved particle-number readout, AQC is capable of finding ground-state solutions for cardinality-constrained MRF MAP problems, but never better than the best classical method. The emphasis is on a native Fock-space formulation: occupations encode multi-valued labels, while number conservation enforces the cardinality constraint without a penalty term. The problem class also provides a benchmark for constrained analog optimization against classical baselines.

\section{Background}

\subsection{Extended Bose--Hubbard Model (eBHM)}

The Bose--Hubbard model has many variations, but we restrict our considerations to the following form, named the Rydberg-dressed extended Bose--Hubbard model~\cite{Weckesser2025}:

\begin{equation}
\label{eq:ebhm}
H = -J \sum_{\langle r, r' \rangle} \left(c_r^\dagger c_{r'} + \mathrm{H.c.}\right)
    - \sum_r \mu(r) n(r)
    + \frac{U}{2} \sum_r {n(r)\left(n(r)-1\right)}
    - V \sum_{\langle r, r' \rangle} \,{n(r) n(r')} .
\end{equation}

Each term will be important to the time-dependent dynamics of the system. The occupation of lattice site $r$ is $n(r)=c_r^\dagger c_r$. The kinetic $J$ term allows nearest-neighbor hopping of bosons. Classically, this can be thought of as the term that allows us to change pixel values at each site. The term $\mu(r)$ is a site-dependent chemical potential that biases the occupation of each lattice site. Classically, the value of $\mu(r)$ encodes the data term, i.e., the noisy image. At each site is the $U$ term, giving the strength of the on-site interaction of bosons. Finally, the pairwise $V$ term describes the strength of the nearest-neighbor interactions via Rydberg dressing.

It will later be convenient to write the Hamiltonian as $H = H_J + H_C$, where $H_J$ is the hopping term and $H_C$ is the remainder of the Hamiltonian, which is also a classical energy function.

\subsection{MRF MAP}

In the context of the following description, MRF MAP is used for denoising an image~\cite{GemanGeman1984}, where each pixel is assigned some label, and the goal is to restore a noisy image by inferring the correct label for each pixel, and changing its label if the inference differs from the currently observed label.

We use the following notation. Let $\mathcal{P}$ be the set of all pixels in an image and $\mathcal{N}$ the set of neighboring pixel pairs. Let $\mathcal{L} = \{l_1, \dots, l_K\}$ be the finite set of labels (e.g., gray levels $\{0, 1, 2, 3, \dots\}$, or object classes such as sky, cloud, mountain, and tree). A labeling $\mathbf{x} = \{x_p \in \mathcal{L} \mid p \in \mathcal{P} \}$ assigns a label to every pixel, and $\mathbf{y} = \{y_p \mid p \in \mathcal{P} \}$ is the observed image (e.g., a noisy version of the true labeling).

The MRF MAP problem is formulated as the following probability maximization problem of finding a labeling $\mathbf{x}$ such that
\begin{equation}
\mathbf{x}^* = \arg\max_{\mathbf{x}} P(\mathbf{x} \mid \mathbf{y}).
\end{equation}
Equivalently, after applying Bayes' rule, we can define an energy function
\begin{equation}
    E(\mathbf{x})=-\log P(\mathbf{y}\mid\mathbf{x})-\log P(\mathbf{x}),
\end{equation}
or more abstractly,
\begin{equation}
    E(\mathbf{x}) = \lambda_{\mathrm{u}}\sum_{p \in \mathcal{P}} D_p(x_p) + \lambda_{\mathrm{p}}\sum_{(p,q) \in \mathcal{N}} \phi_{pq}(x_p, x_q),
\end{equation}
where $D_p$ is the unary (data) potential, $\phi_{pq}$ is the pairwise potential, and $\lambda_{\mathrm{u}}$ and $\lambda_{\mathrm{p}}$ are the weights of the unary and pairwise energies, respectively. For the comparison of the classical methods to the quantum methods, we consider quadratic unary and pairwise potentials:
\begin{equation}
\label{eq:quadMRFMAP}
    E(\mathbf{x}) = \lambda_{\mathrm{u}}\sum_{p \in \mathcal{P}} (x_p-y_p)^2 + \lambda_{\mathrm{p}}\sum_{(p,q) \in \mathcal{N}} (x_p-x_q)^2 .
\end{equation}

\subsection{Classical MRF MAP Solvers}

We introduce two common classical solvers, iterated conditional modes (ICM) and graph cuts, and explain how they can be used to solve the constrained MRF MAP problem.

\paragraph{Iterated conditional modes.}
Iterated conditional modes (ICM)~\cite{Besag1986} is a greedy algorithm that iterates over pixels. That is, for each pixel, test every label and compute the energy, then choose the label that gives the lowest energy. Repeat this process over the image until there are no label changes in a given iteration. The runtime of ICM is $O(LPT)$, where $L$ is the number of labels, $P$ is the number of pixels, and $T$ is the number of iterations until no labels change. The algorithm is relatively fast, requires little memory, and is perhaps the simplest to implement. Because it is greedy, ICM can be prone to settling in local energy minima, and missing the optimal solution.

\paragraph{Graph cuts.}
The graph-cut algorithm~\cite{Boykov2001} involves the following steps. First, consider two labels $l$ and $l'$. Construct a graph such that $l$ is the source and $l'$ is the sink. Connect each pixel (node) with edges to the source and sink nodes, assigning weights that encode the unary potential of assigning the pixel label $l$ or $l'$. Similarly, connect each node with an edge to each of its neighbors, encoding the pairwise potential between the node and its neighbor. Finally, take a minimum cut (by the max-flow/min-cut theorem, equivalently a maximum flow). After the cut, the terminal to which each node remains connected gives its label. This is exact for binary labeling, and approximate for multi-labeling.
The algorithm for multi-labeling is essentially the same, and reduces the problem to a series of binary problems, where we ask ``Should a pixel keep its current label, or change to some other label $l$?'' The runtime of graph cuts is generally $O(TLC)$, where $T$ is the number of iterations needed for testing each label in the multi-label case, $L$ is the number of labels, and $C$ is the cost of one graph cut, which typically runs in linear to cubic time for the special problems of computer vision using the Boykov--Kolmogorov algorithm~\cite{BoykovKolmogorov2004}. Graph-cut algorithms are generally very effective for computer vision (CV) problems, and are capable of finding the global minimum for any binary labeling. With more than two labels, the algorithm still gives good approximations. The downside to this algorithm is that it assumes that the pairwise potential is metric/submodular (the same restrictions as a distance-based pairwise potential). Notably, the pairwise potential used for our denoising is not metric, so a solution with $\alpha$-expansion is not guaranteed. $\alpha\text{-}\beta$ swap is unaffected. 

\section{Fock Space Encoding}

We use an encoding scheme that uses the more natural Fock space for encoding an image in a Hamiltonian, as previously explored for optimization problems by Khosravi et al.~\cite{MIPBosonFock}. Explicitly stated, each pixel $p$ with label $x_p \in \{0,\dots,K-1\}$ is represented by the occupation $n_p = x_p$ of the corresponding lattice site, with $K - 1 = n_{\max}$, so that a labeling $\mathbf{x}$ corresponds to the Fock state $\ket{\mathbf{n}} = \bigotimes_{p\in\mathcal{P}}\ket{n_p}$. The total intensity constraint then restricts the system to the fixed-particle-number subspace
\begin{equation}
    \mathcal{H}_N = \operatorname{span}\Big\{\ket{\mathbf{n}} : \sum_{p \in \mathcal{P}} n_p = N \Big\}.
\end{equation}
This constraint is enforced by particle-number conservation in the eBHM, $[H, \hat N] = 0$ with $\hat N = \sum_p n_p$, which the number-conserving tensor-network simulation preserves exactly. With this encoding in mind, we make the direct mapping of the intensity-constrained MRF MAP problem onto the eBHM. Beginning with Eq.~\eqref{eq:quadMRFMAP} and substituting $n_p$ for $x_p$, we expand
\begin{equation}
    E(\mathbf{n}) = \lambda_{\mathrm{u}}\sum_{p \in \mathcal{P}} \left(n_p^2+y_p^2 -2n_py_p\right) + \lambda_{\mathrm{p}}\sum_{(p,q) \in \mathcal{N}} \left(n_p^2+n_q^2-2n_pn_q\right).
\end{equation}
Now introduce the coordination number $d_p$, the number of neighbors of pixel $p$. Pixels in the bulk have $d_p = 4$, pixels on an edge have $d_p = 3$, and pixels in a corner have $d_p = 2$. Each $n_p^2$ appears in the pairwise sum once for every edge incident to $p$, so
\begin{equation}
    \sum_{(p,q) \in \mathcal{N}} \left(n_p^2+n_q^2\right) = \sum_{p \in \mathcal{P}} d_p\, n_p^2 ,
\end{equation}
while the cross terms $n_p n_q$ couple distinct pixels and remain a sum over edges:
\begin{equation}
    E(\mathbf{n}) = \sum_{p \in \mathcal{P}} \left(\lambda_{\mathrm{u}}+\lambda_{\mathrm{p}} d_p\right) n_p^2 - 2\lambda_{\mathrm{u}}\sum_{p \in \mathcal{P}} y_p n_p - 2\lambda_{\mathrm{p}}\sum_{(p,q) \in \mathcal{N}} n_p n_q + \lambda_{\mathrm{u}}\sum_{p \in \mathcal{P}} y_p^2 .
\end{equation}
Writing $n_p^2 = n_p(n_p-1) + n_p$ and collecting the terms linear in $n_p$ gives
\begin{equation}
\label{eq:Emapped}
    E(\mathbf{n}) = \sum_{p \in \mathcal{P}} \frac{U_p}{2}\, n_p(n_p-1) - \sum_{p \in \mathcal{P}} \mu_p n_p - V\sum_{(p,q) \in \mathcal{N}} n_p n_q + \lambda_{\mathrm{u}}\sum_{p \in \mathcal{P}} y_p^2 ,
\end{equation}
with
\begin{equation}
\label{eq:params}
     U_p = 2\left(\lambda_{\mathrm{u}}+\lambda_{\mathrm{p}} d_p\right), \qquad \mu_p = 2\lambda_{\mathrm{u}} y_p-\frac{U_p}{2}, \qquad V = 2\lambda_{\mathrm{p}} .
\end{equation}
The last term in Eq.~\eqref{eq:Emapped} is independent of $\mathbf{n}$ and is dropped, as it shifts all energies uniformly and does not affect the minimizer. The remaining terms have the form of $H_C$ in Eq.~\eqref{eq:ebhm}, with a site-dependent on-site interaction $U_p$. Since $H_C$ is diagonal in the occupation basis, $\bra{\mathbf{n}}H_C\ket{\mathbf{n}} = E(\mathbf{n}) - \lambda_{\mathrm{u}}\sum_p y_p^2$, and the ground state of $H_C$ within $\mathcal{H}_N$ is the constrained MAP labeling $\mathbf{x}^*_N = \arg\min_{\sum_p x_p = N} E(\mathbf{x})$.

The caveat to this mapping is $d_p$: because it takes different values on corner, edge, and bulk pixels, the exact mapping requires an on-site interaction $U_p$ that is non-uniform in space, which is difficult to engineer on a standard optical lattice. We therefore take the uniform bulk value $U = 2(\lambda_{\mathrm{u}} + z\lambda_{\mathrm{p}})$ with $z = 4$, and $\mu_p = 2\lambda_{\mathrm{u}} y_p - U/2$. Repeating the expansion above, the diagonal energy of this Hamiltonian is
\begin{equation}
\label{eq:ED}
    \bra{\mathbf{n}}H_C\ket{\mathbf{n}} = \underbrace{E(\mathbf{n}) + \lambda_{\mathrm{p}}\sum_{p \in \mathcal{P}} \left(z - d_p\right) n_p^2}_{E_{\mathrm{D}}(\mathbf{n})} .
\end{equation}
The additional term, $\lambda_{\mathrm{p}}\big(\sum_{e \in \text{edges}} n_e^2 + 2\sum_{c \in \text{corners}} n_c^2\big)$, depends on the configuration and is not a constant shift. It is exactly the smoothness penalty between each boundary pixel and $z - d_p$ fixed exterior pixels with value zero. A uniform on-site interaction therefore realizes the quadratic MRF of Eq.~\eqref{eq:quadMRFMAP} with zero-padded (Dirichlet) boundary conditions, $E_{\mathrm{D}}$, and all quantum and classical solvers below are scored on this energy through $H_C$.

\section{Methods}

\subsection{Data}

The clean data is a set of nine images of different digits, $7\times7$ pixels in size, with three pixel values of black, white, and grey. The data was hand-drawn. Eight images were used for calibration. The remaining picture, a $2$, was used for testing. When the image is noised, each pixel is given a probability of flipping to a different pixel value. Therefore, each run instance at the same flip probability only differs by the seed from which the noise is added.

\subsection{Quantum Annealing Algorithm}

To effectively find a ground state solution for MRF MAP using the eBHM, we opt for a quasi-adiabatic algorithm~\cite{FarhiAdiabatic}. From empirical tests, we propose the best method of adiabatically ramping the eBHM is by again splitting the Hamiltonian into $H_C$ and $H_J$.

\paragraph{Initial ground state solving.} Using the density matrix renormalization group algorithm (DMRG)~\cite{White1992,White1993,Schollwoeck2005,Schollwoeck2011}, the ground state of the initial Hamiltonian in a superfluid state is found at the maximum hopping $J_{\mathrm{i}}$, without the chemical potential $\mu$:
\begin{equation}
H_{\mathrm{GS}} = -J_{\mathrm{i}} \sum_{\langle r, r' \rangle} \left(c_r^\dagger c_{r'} + \mathrm{H.c.}\right)
    + \frac{U}{2} \sum_r {n(r)\left(n(r)-1\right)}
    - V \sum_{\langle r, r' \rangle} \,{n(r) n(r')} .
\end{equation}
The two-site DMRG is allowed to take at most 30 sweeps to find the ground state, with maximum bond dimension $\chi=200$ and a target truncation error of $10^{-4}$. This ground state is then used as the starting point for the TDVP evolution.

After the DMRG ground state is found, we begin time evolution. An initial quench is performed by adding the chemical potential, meaning that at the initial time step, the Hamiltonian is representative of the full eBHM. We found in a preliminary test that a quench gives better performance than a second ramp, and in practice this is also easier experimentally. Then adiabatic ramping is begun. $H_C$ is held constant in time, while $H_J$ is decreased in time, canonically written as:
\begin{equation}
    H(t) = s(t)H_J+H_C,
\end{equation}
where $s(t)$ are various functions controlling the value of $J$ in time, where $J(t)=s(t)J_i$. Different functions for $s(t)$ were tested empirically, and explained in paragraph c below.

TeNPy (Tensor Network Python)~\cite{TeNPy2018,TeNPyCode,TeNPyCodeRelease} was used for simulation and testing of the eBHM for MRF MAP inference. TeNPy uses matrix product states (MPS) and matrix product operators (MPO) to efficiently simulate highly correlated many-body quantum states.

\paragraph{Lattice parameters.} In the TeNPy implementation of the lattice, each site has $n_{\max} = 2$, and the total particle number is conserved by the MPS. The lattice implemented is a $7\times 7$ square lattice mapped to a one-dimensional MPS. We choose $\lambda_\mathrm{u}=1$ and $\hbar=1$, meaning that energies are in units of $\lambda_\mathrm{u}$ and times are in units of $\hbar/\lambda_{\mathrm{u}}$. The value of $\lambda_\mathrm{p} = 0.2$ was chosen using the calibration images. The values of the Hamiltonian parameters are as follows: $U=3.6$, $J_\mathrm{i}=6$, $J_\mathrm{f}=0$, $V=0.4$, and $\mu  \in \{-1.8, 0.2, 2.2\}$, corresponding to pixel values $0,1,$ and $2$.

\paragraph{Time evolution.}\label{para:timeevo} Two-site TDVP is used as the time evolution method for the adiabatic ramp, with the bond dimension capped at $\chi = 200$, with some checks using $\chi = 300$. Over a total evolution time $T=20$, the hopping is ramped down from $J_{\mathrm{i}}$ to $J_{\mathrm{f}}$. We use two ramp shapes: a linear ramp, and a ``slow-end'' ramp made of two linear pieces, in which $J$ falls from 6 to 0.5 during the first $T/2$ and from 0.5 to 0 during the second $T/2$. The Hamiltonian is evaluated at the midpoint of each time step, and the step size is adapted so that $z J(t)\, dt = 2.6$ (with $z = 4$), limited to $0.02 \le dt \le 0.2$. Two additional steps are taken at $J_{\mathrm{f}}$ before readout. A $T = 20$ ramp takes 122 steps (linear) or 113 steps (slow-end).

\paragraph{Readout.} We compare two readout methods of the quantum state for finding the constrained MRF MAP solution. The first is \textit{Fixed-$N$} readout, which is carried out in three steps. First, we compute $\langle n \rangle$ for the output state using TeNPy. Then each site is rounded to its nearest occupation level, not exceeding the maximum occupation of any site. Finally, the difference between $N$ and the rounded total particle number is computed, and particles are distributed to sites, in order of how large its rounding was. In this step, sites already at their maximum occupation value are never given an additional particle. The other readout method is \textit{Best Shot}. In this method, 1000 projective measurements are taken of the final state in TeNPy. For each measurement, $H_C$ is computed, and the measurement with the lowest value is kept.

\subsection{Classical Baselines}
All classical solvers are restricted to the same sector $N$ and scored on $H_C$.
The \textit{exact solver} uses dynamic programming over the columns of the image. The state is the configuration of one column ($3^7 = 2187$ possibilities) together with the number of particles placed so far. This returns the certified constrained optimum $\mathbf{x}^*_N$.
More traditionally for MRF MAP, \textit{ICM} and \textit{graph cuts} are also used as comparisons. ICM performs greedy descent using particle-conserving moves, where each step moves one boson from any site to any other site, rather than changing a pixel value arbitrarily. The descent stops when no move lowers $H_C$, or after 5000 moves. We keep the best of five starting points: the noisy image (adjusted to $N$ particles if necessary), and four random configurations with $N$ particles.
For \textit{graph cuts}, we run $\alpha$-$\beta$ swap and $\alpha$-expansion~\cite{Boykov2001} on the unconstrained problem with an added uniform chemical-potential shift that acts as a Lagrange multiplier for $N$. The shift is found by bisection. If some shift gives exactly $N$ particles, that labeling is kept; otherwise, the nearest solutions are adjusted to have $N$ particles with single-particle moves. In both cases the result is then polished with ICM.

\section{Results}

\begin{figure}[htbp]
    \centering
    \includegraphics[width=0.9\linewidth]{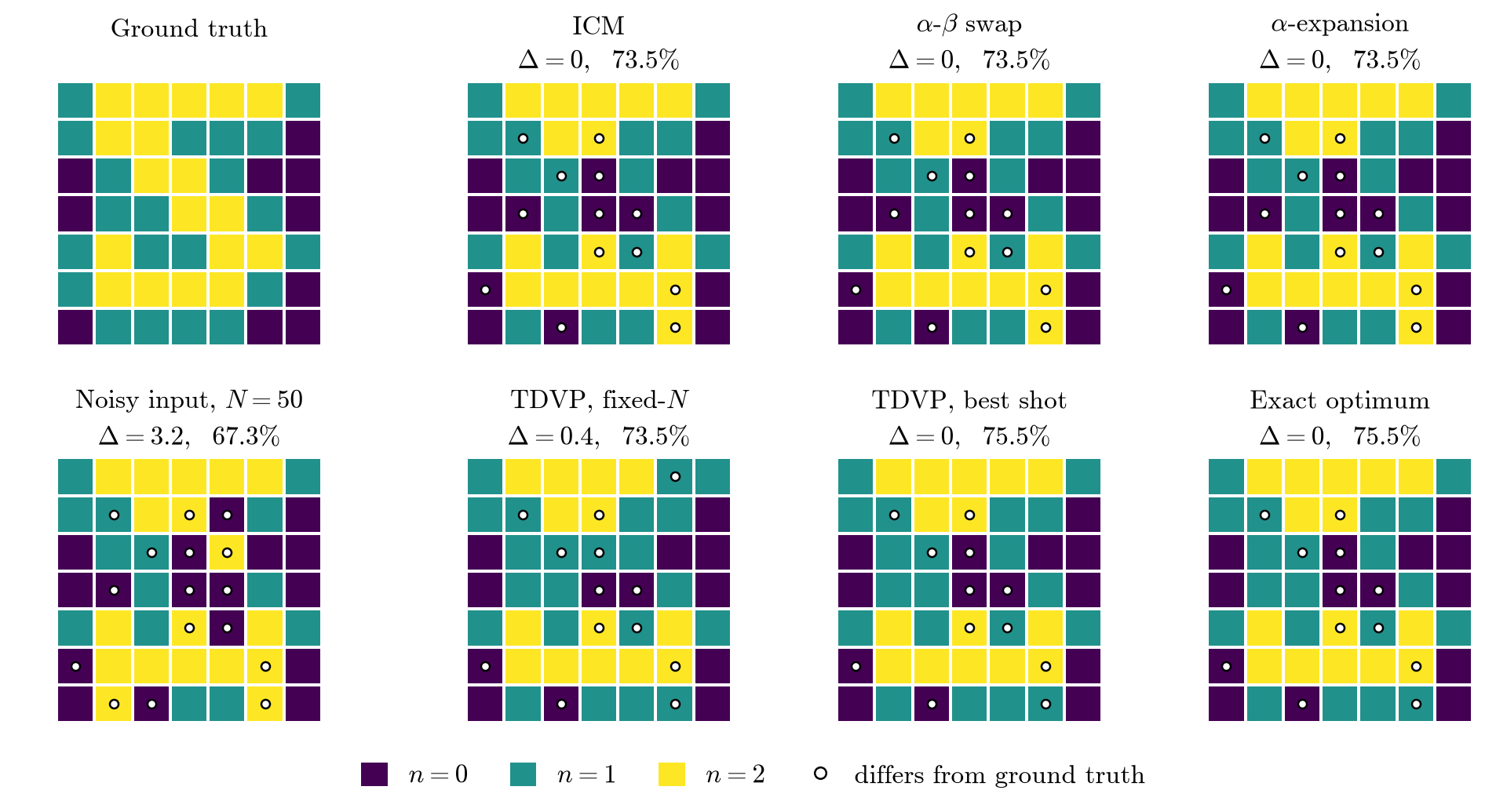}
    \caption{An example run of the adiabatic algorithm ($p_{\mathrm{flip}}=0.25$, slow-end ramp, $T=20$, $\chi=200$, $N=50$). Shown are the ground-truth image with the noisy input below it, and the outputs of the classical (top row) and quantum (bottom row) solvers. Open circles mark pixels whose values differ from the ground truth; each panel also lists its energy gap $\Delta$ and its pixel accuracy relative to the ground truth.}
    \label{fig:example_run}
\end{figure}

We measure solver performance by the energy gap to the constrained optimum and by the pixel accuracy relative to the ground-truth image. The energy gap is
\begin{equation}
\Delta = H_C(\mathbf{x}) - H_C(\mathbf{x}^*_N) ,
\end{equation}
where $\Delta = 0$ means the constrained optimum was found. An example run is shown in Fig.~\ref{fig:example_run}.

\begin{figure}[htbp]
    \centering
    \includegraphics[width=\linewidth]{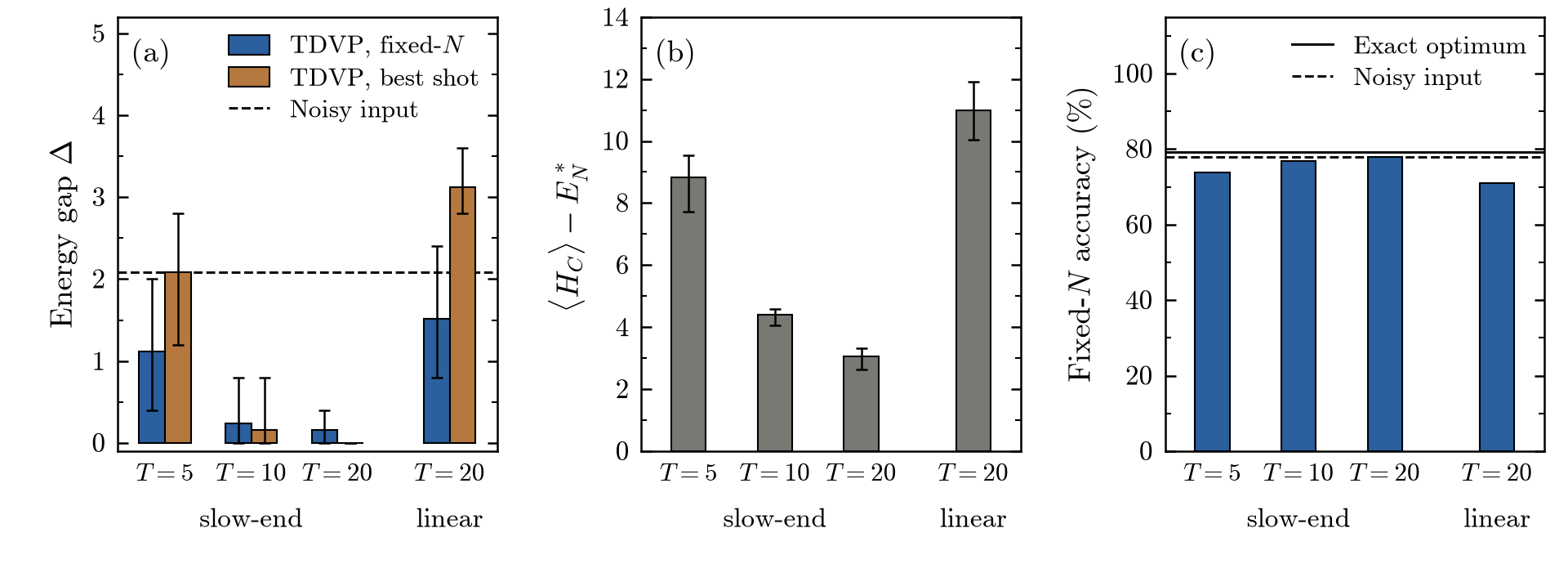}
    \caption{Effect of the ramp shape and duration on the five $p_{\mathrm{flip}} = 0.25$ instances ($\lambda_{\mathrm{p}} = 0.2$, $\chi = 200$, $N = \sum_p y_p$, 1000 shots). (a) Energy gap $\Delta$ of the fixed-$N$ readout and the best shot; bars are means over the five instances, error bars span the smallest to the largest value, and a bar of zero height appears as a horizontal line at $\Delta = 0$. The dashed line is the mean gap of the noisy input. (b) Mean energy of the final state above the constrained optimum, $\braket{\Delta} = \braket{H_C} - E^*_N$, with error bars as in (a). (c) Mean pixel accuracy of the fixed-$N$ readout, with the accuracies of the exact constrained optimum (solid line) and the noisy input (dashed line). ICM, $\alpha$-$\beta$ swap and $\alpha$-expansion reach $\Delta = 0$ in all five instances. The values are listed in Table~\ref{tab:ramptime}.}
    \label{fig:ramptime}
\end{figure}

\begin{figure}[t]
    \centering
    \includegraphics[width=\linewidth]{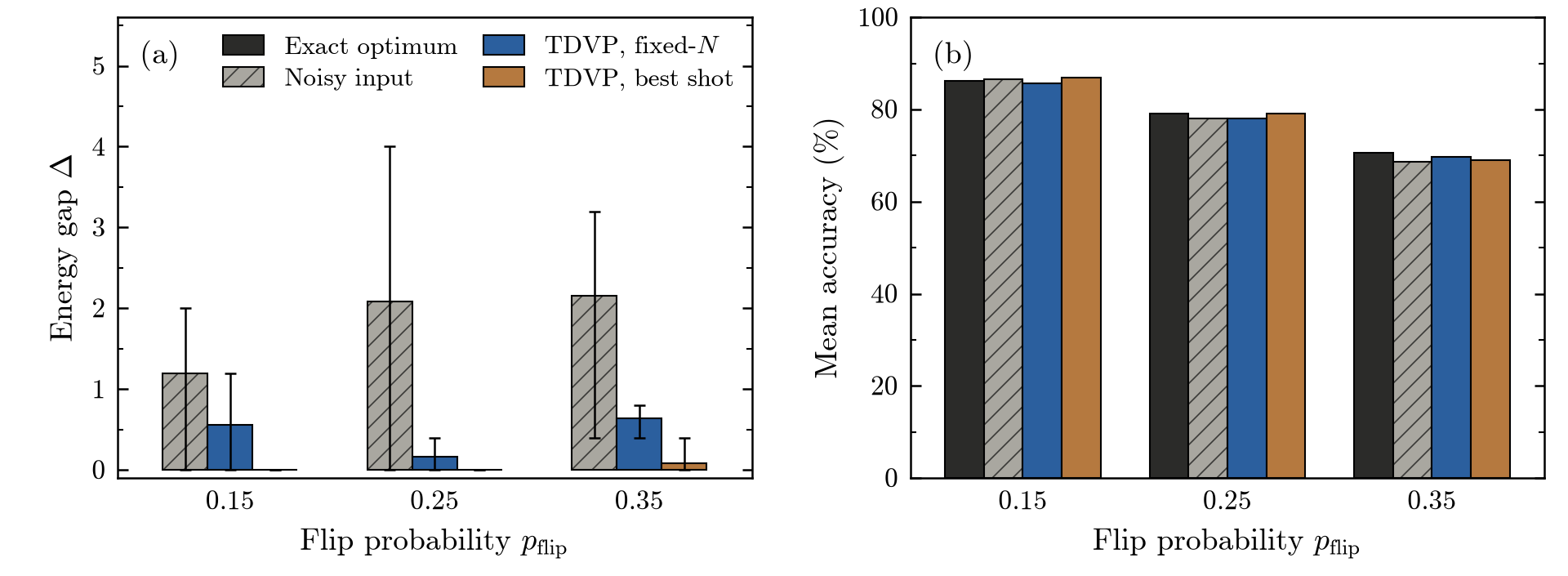}
    \caption{Energy gap and pixel accuracy versus flip probability $p_{\mathrm{flip}}$ (slow-end ramp, $T = 20$, $\chi = 200$, $\lambda_{\mathrm{p}} = 0.2$, $N = \sum_p y_p$, five instances per value of $p_{\mathrm{flip}}$). (a) Energy gap $\Delta$ of the noisy input, the fixed-$N$ readout and the best shot of 1000 projective measurements; bars are means, error bars span the smallest to the largest value over the five instances, and a bar of zero height appears as a horizontal line at $\Delta = 0$. (b) Mean pixel accuracy relative to the ground-truth image; one pixel is 2.0 percentage points. ICM and $\alpha$-$\beta$ swap reach $\Delta = 0$ in all 15 instances, and $\alpha$-expansion in 14. The values are listed in Table~\ref{tab:noise}.}
    \label{fig:noise}
\end{figure}

\begin{figure}[b]
    \centering
    \includegraphics[width=\linewidth]{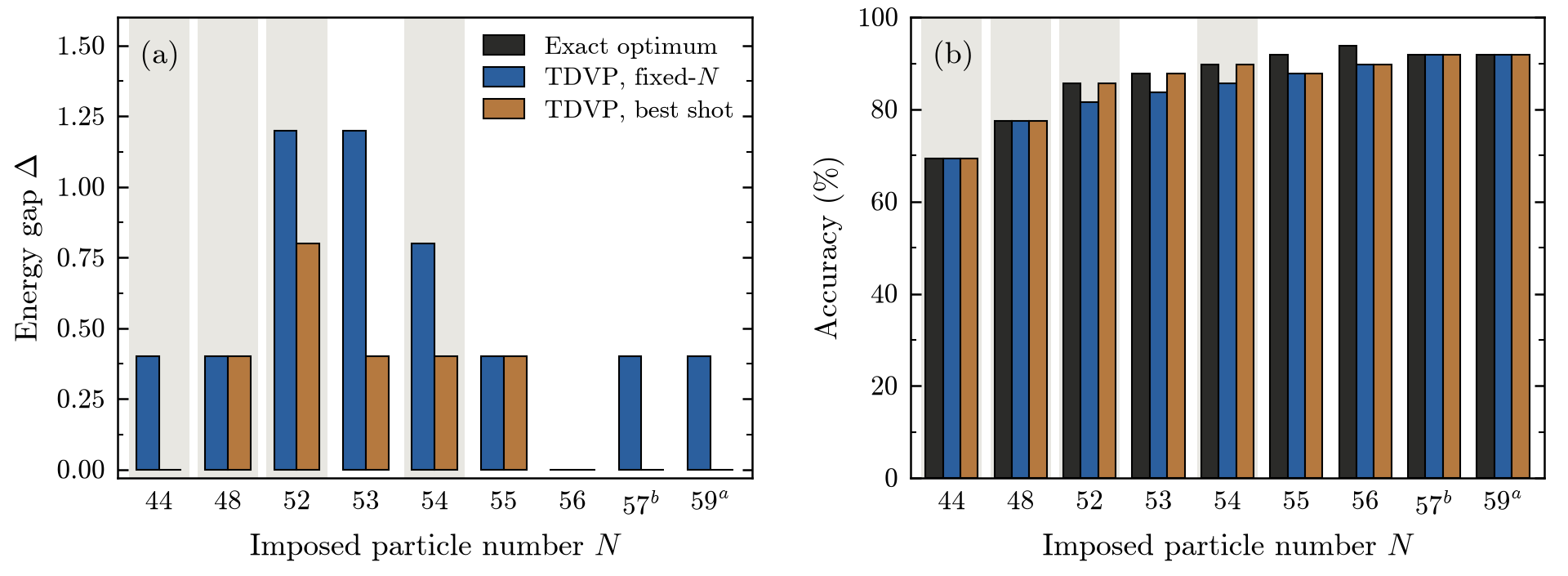}
    \caption{Energy gap and pixel accuracy versus imposed particle number $N$ for one noisy image ($p_{\mathrm{flip}} = 0.15$, $\lambda_{\mathrm{p}} = 0.2$, slow-end ramp, $T = 20$, $\chi = 200$, 1000 shots). (a) Energy gap $\Delta$ of the fixed-$N$ readout and the best shot. (b) Pixel accuracy of the exact constrained optimum $\mathbf{x}^*_N$ and of the two readouts. As in Table~\ref{tab:nsweep}, $^{a}$ marks the particle number of the noisy image, $N = \sum_p y_p = 59$, and $^{b}$ that of the ground-truth image, $N = 57$. For the shaded values of $N$, no uniform chemical-potential shift gives exactly $N$ particles. A bar of zero height appears as a horizontal line at $\Delta = 0$. ICM, $\alpha$-$\beta$ swap and $\alpha$-expansion reach $\Delta = 0$ at every $N$. The values are listed in Table~\ref{tab:nsweep}.}
    \label{fig:nsweep}
\end{figure}

A variety of experiments were performed to test the efficacy of the quantum algorithm for solving the constrained MRF MAP problem.
Figure~\ref{fig:ramptime} shows the effect of the ramp shape and duration on solution quality. Figure~\ref{fig:noise} shows how the solvers perform for different amounts of noise added to the ground-truth image. Figure~\ref{fig:nsweep} shows how they perform for different imposed particle numbers $N$. The plotted values are listed in Tables~\ref{tab:ramptime}--\ref{tab:nsweep} of Appendix~\ref{app:tables}.

Figure~\ref{fig:ramptime} compares ramps on the same five instances ($p_{\mathrm{flip}} = 0.25$). With the slow-end ramp every measure improves as $T$ increases from 5 to 10 and 20: the mean fixed-$N$ gap falls from 1.12 to 0.16, the best shot reaches the optimum in 0, 4 and 5 of the 5 instances, and the mean energy gap between the final state and the optimum falls from 8.8 to 3.0. The linear ramp with $T = 20$ does worse on all of these measures than the slow-end ramp with $T = 5$, which is four times shorter. Therefore, the time spent at small hopping is what dictates solution quality. The linear ramp spends 1.7 time units at $J < 0.5$, while the slow-end ramps spend $T/2 = 2.5$, $5$ and $10$. Short ramps also cost pixel accuracy. The fixed-$N$ readout is less accurate than the noisy input (78.0\%) for $T \leq 10$ and for the linear ramp, and as accurate at $T = 20$. The summed truncation error grows with the number of time steps, from 0.05 at $T = 5$ to 0.17 at $T = 20$. Below, the comparison in which we increase the maximum bond dimension to $\chi = 300$  shows that an increase in bond dimension does not change results.

Figure~\ref{fig:noise} shows the energy gap and pixel accuracy as a function of the flip (noising) probability, $p_{\mathrm{flip}}$, with $N = \sum_p y_p$, the slow-end ramp, and $T = 20$. The best of 1000 shots reaches the constrained optimum in 14 of the 15 instances; the exception, at $p_{\mathrm{flip}} = 0.35$, has $\Delta = 0.4$. The fixed-$N$ readout reaches the optimum in 4 of the 15 instances. In the 12 instances where the noisy input is not already optimal, the fixed-$N$ gap is smaller than that of the noisy input in 11 and equal in one. In the other three instances the noisy input is itself the constrained optimum, and the fixed-$N$ readout has $\Delta = 0.4$, $0.8$ and $0$.

The energy gap of a single shot lies on average between 2.2 and 4.1 above the optimum, so the best-shot result relies on taking many measurements and evaluating $H_C$ for each, choosing the shot which has the lowest energy gap. The classical solvers do at least as well in energy as quantum methods. ICM and $\alpha$-$\beta$ swap reach $\Delta = 0$ in all 15 instances, and $\alpha$-expansion in 14 of 15. In the one instance that $\alpha$-expansion misses, the best shot finds the optimum.

Pixel accuracy differs little between the methods. One pixel is 2.0 percentage points of accuracy to the $7\times7$ ground truth image, and at every noise level the mean accuracies of the exact optimum, the noisy input and the fixed-$N$ readout agree to within one pixel. The exact optimum is more accurate than the noisy input at $p_{\mathrm{flip}} = 0.25$ and $0.35$, and slightly less accurate at $p_{\mathrm{flip}} = 0.15$. Importantly, the optimal solution for an intensity constraint of value $N$ is often not unique, as many solutions can be reconfigurations that give the same energy. In 12 of the 15 instances the noisy input and the solver outputs contain at least two different labelings with $\Delta = 0$, and in 8 of these the optimal labelings differ in accuracy by up to two pixels. The ``Exact'' accuracy is therefore that of one optimum, the one returned by the exact solver, and differences of a pixel or two between methods are within the spread among optimal labelings. We did not check whether the quantum solver would converge to any particular solution more often in the case of degenerate optimal solutions, and the question remains open.

Figure~\ref{fig:nsweep} varies the imposed total particle number for one image ($p_{\mathrm{flip}} = 0.15$). The noisy image has $\sum_p y_p = 59$ particles and the ground truth has 57. The exact constrained optimum is most accurate at $N = 56$ (93.9\%), compared with 91.8\% at $N = \sum_p y_p = 59$, so a better estimate of $N$ than the one the noisy image gives can improve the reconstruction, with respect to the ground truth image. The best shot reaches the optimum at $N = 44$, 56, 57 and 59 and is within 0.8 of it elsewhere. The fixed-$N$ readout reaches the optimum only at $N = 56$. Furthermore, the optimum at $N = 56$ is degenerate. The readouts find an optimal solution that is 89.8\% accurate, while the exact solver finds an optimal solution that is 93.9\% accurate.

For $N = 44$, 48, 52 and 54, no uniform chemical-potential shift gives exactly $N$ particles, because these values lie above the lower convex hull of the optimal energy as a function of $N$~\cite{Everett1963}. The graph cuts then rely on the repair step, as they also do at $N = 56$ and 59, where the bisection does not land on $N$ either. The three classical solvers still reach $\Delta = 0$ at every $N$. The quantum evolution conserves $N$ and needs no multiplier, but its gaps at these values are similar to those at neighboring values of $N$.

To check convergence in the bond dimension, we repeated two of the $p_{\mathrm{flip}} = 0.25$ instances of Table~\ref{tab:noise} with $\chi = 300$. The summed truncation error falls from 0.16 and 0.17 to 0.07 and 0.09. The fixed-$N$ gap, the best-shot gap and the fixed-$N$ accuracy are unchanged, and $\braket{H_C} - E^*_N$ changes by less than 0.02. We therefore use $\chi = 200$ for all other runs.

\section{Discussion}

To summarize the comparison of quantum vs.\ classical methods, we first emphasize that we do not find any evidence for quantum advantage on these sorts of problems at this scale. We find that the quantum solvers, at best, can match the classical case, but this is not always the case. Further, the classical solvers almost never struggle for these problems. The caveat to this point is that the $7\times 7$ lattice is an extremely small scale compared to the practical application size of this problem, and the relationship between solution optimality and image size is unexplored here, for both quantum and classical solvers. Performance at larger image sizes and label counts remains an open question.

The practicality of these quantum methods is also uncertain. The Fock-space encoding avoids a multi-qubit label encoding, but its experimental usefulness remains to be established. We acknowledge that number-resolved site readout for lattice systems is not a feature that is commonly implemented in experiments today, and is a core factor in our methods.

Together, the mapping and classical comparisons provide a testbed for studying constrained analog quantum optimization, including the effect of ramp schedules, subject to the experimental requirements above.

\begin{acknowledgments}

I would like to thank Xun Gao, Su-Kuan Chu, Guangkuo Liu, and Alec Cao for their support and guidance.

\end{acknowledgments}

\appendix

\section{\label{app:tables}Data tables}

Tables~\ref{tab:ramptime}--\ref{tab:nsweep} list the values plotted in Figs.~\ref{fig:ramptime}--\ref{fig:nsweep}.

\begin{table}[htbp]
\caption{\label{tab:ramptime}Energy gap versus ramp shape and duration ($\lambda_{\mathrm{p}} = 0.2$, $p_{\mathrm{flip}} = 0.25$, $\chi = 200$, $N = \sum_p y_p$, the same five instances in every row, 1000 shots each). The numbers in parentheses count the instances with $\Delta = 0$. $\braket{H_C} - E^*_N$ is the mean energy of the final state above the constrained optimum, and ``Acc.'' is the mean pixel accuracy of the fixed-$N$ readout. The last column is the largest summed TDVP truncation error over the five runs. For reference, the noisy input has $\Delta = 2.08$ (1/5 optimal) and 78.0\% accuracy, the exact constrained optimum has 79.2\% accuracy, and ICM, $\alpha$-$\beta$ swap and $\alpha$-expansion all have $\Delta = 0$ (5/5).}
\begin{ruledtabular}
\begin{tabular}{lcccccc}
 & & Fixed-$N$ & Best shot & & & \\
Ramp & $T$ & $\Delta$ (Opt.) & $\Delta$ (Opt.) & $\braket{H_C} - E^*_N$ & Acc. (\%) & Trunc. \\ \hline
slow-end & 5 & 1.12 (0/5) & 2.08 (0/5) & 8.8 & 73.9 & 0.05 \\
slow-end & 10 & 0.24 (3/5) & 0.16 (4/5) & 4.4 & 76.7 & 0.10 \\
slow-end & 20 & 0.16 (3/5) & 0.00 (5/5) & 3.0 & 78.0 & 0.17 \\ \hline
linear & 20 & 1.52 (0/5) & 3.12 (0/5) & 11.0 & 71.0 & 0.25 \\
\end{tabular}
\end{ruledtabular}
\end{table}

\begin{table}[htbp]
\caption{\label{tab:noise}Mean energy gap and pixel accuracy versus flip probability $p_{\mathrm{flip}}$ (slow-end ramp, $T = 20$, $\chi = 200$, $\lambda_{\mathrm{p}} = 0.2$, $N = \sum_p y_p$, five instances per row). The numbers in parentheses count the instances with $\Delta = 0$. ``Best shot'' is the lowest-energy configuration among 1000 projective measurements of the final state. Accuracies are relative to the ground-truth image; ``Exact'' is the accuracy of the constrained optimum $\mathbf{x}^*_N$ found by the exact solver. ICM and $\alpha$-$\beta$ swap reached $\Delta = 0$ in all 15 instances, and $\alpha$-expansion in 14 (the exception, at $p_{\mathrm{flip}} = 0.35$, has $\Delta = 0.4$).}
\begin{ruledtabular}
\begin{tabular}{lccccccc}
 & \multicolumn{3}{c}{Energy gap $\Delta$} & \multicolumn{4}{c}{Accuracy (\%)} \\
$p_{\mathrm{flip}}$ & Noisy & Fixed-$N$ & Best shot & Exact & Noisy & Fixed-$N$ & Best shot \\ \hline
0.15 & 1.20 (2/5) & 0.56 (1/5) & 0.00 (5/5) & 86.1 & 86.5 & 85.7 & 86.9 \\
0.25 & 2.08 (1/5) & 0.16 (3/5) & 0.00 (5/5) & 79.2 & 78.0 & 78.0 & 79.2 \\
0.35 & 2.16 (0/5) & 0.64 (0/5) & 0.08 (4/5) & 70.6 & 68.6 & 69.8 & 69.0 \\
\end{tabular}
\end{ruledtabular}
\end{table}

\begin{table}[htbp]
\caption{\label{tab:nsweep}Energy gap versus imposed particle number $N$ for one noisy image ($\lambda_{\mathrm{p}} = 0.2$, $p_{\mathrm{flip}} = 0.15$, slow-end ramp, $T = 20$, $\chi = 200$, 1000 shots). $^{a}$$N = \sum_p y_p = 59$, the particle number of the noisy image (this run also appears in Table~\ref{tab:noise}). $^{b}$$N = 57$, the particle number of the ground-truth image. ``Exact acc.'' is the pixel accuracy of the constrained optimum $\mathbf{x}^*_N$ found by the exact solver, and ``Fixed-$N$ acc.'' and ``Best-shot acc.'' are the accuracies of the fixed-$N$ and best-shot readouts. ICM, $\alpha$-$\beta$ swap and $\alpha$-expansion reached $\Delta = 0$ at every $N$.}
\begin{ruledtabular}
\begin{tabular}{rccccc}
$N$ & Exact acc. (\%) & $\Delta$ fixed-$N$ & $\Delta$ best shot & Fixed-$N$ acc. (\%) & Best-shot acc. (\%) \\ \hline
44 & 69.4 & 0.4 & 0.0 & 69.4 & 69.4 \\
48 & 77.6 & 0.4 & 0.4 & 77.6 & 77.6 \\
52 & 85.7 & 1.2 & 0.8 & 81.6 & 85.7 \\
53 & 87.8 & 1.2 & 0.4 & 83.7 & 87.8 \\
54 & 89.8 & 0.8 & 0.4 & 85.7 & 89.8 \\
55 & 91.8 & 0.4 & 0.4 & 87.8 & 87.8 \\
56 & 93.9 & 0.0 & 0.0 & 89.8 & 89.8 \\
57$^{b}$ & 91.8 & 0.4 & 0.0 & 91.8 & 91.8 \\
59$^{a}$ & 91.8 & 0.4 & 0.0 & 91.8 & 91.8 \\
\end{tabular}
\end{ruledtabular}
\end{table}

\clearpage
\bibliography{citations}

\end{document}